\documentclass[11pt]{article}
\usepackage[preprint]{acl}
\usepackage[T1]{fontenc}
\usepackage[utf8]{inputenc}
\usepackage{times}
\usepackage{latexsym}
\usepackage{microtype}

\usepackage{amsmath,amssymb,booktabs,graphicx,array}

\title{TideSVC: Disentangled Bilingual Singing Voice Conversion with Pitch-Aware Interaction and Unified Streaming}

\author{
  Yingzhe Ma$^{1}$,
  Yuzhe Liang$^{2}$,
  Qixi Zheng$^{2}$,
  Haina Zhu$^{2}$,
  Kangwen Zhou$^{1}$,
  Jianwei Yu$^{3}$,
  Xie Chen$^{2}$\thanks{Corresponding author.} \\
  $^{1}$University of Electronic Science and Technology of China \\
  $^{2}$Shanghai Jiao Tong University \quad
  $^{3}$Alibaba Group \\
  \texttt{2024090912018@std.uestc.edu.cn}, \texttt{chenxie95@sjtu.edu.cn}
}

\begin{document}
\maketitle

\begin{abstract}
Zero-shot singing voice conversion transforms a source singer's voice into an unseen target timbre while preserving the original lyrics and melody. Unlike speech, singing stretches vowels across wide pitch ranges, making it difficult to keep pitch stable on long notes while avoiding local source timbre leakage. Most high-fidelity systems also rely on full-utterance context, which prevents direct real-time streaming. We propose \textbf{TideSVC}, a compact bilingual framework for singing voice conversion. Using speaker probing, we show that codec residuals carry hidden source identity, motivating TideSVC to retain only content features and suppress source timbre leakage. To preserve lyrics, melody, and target identity, TideSVC conditions synthesis on explicit pitch and adds auxiliary phonetic and speaker-identity supervision during training. TideSVC also avoids full-utterance attention through local frame interaction conditioned on pitch. A preference alignment step then balances fidelity and naturalness. We evaluate TideSVC against seven recent baselines across bilingual benchmarks, five stress suites, fine-grained diagnostics on sustained notes and local leakage, and a blind listening study. It consistently outperforms strong open-source systems in speaker similarity, pitch accuracy, and naturalness, while maintaining competitive lyric intelligibility and sharply cutting local timbre leakage. Without retraining, the same weights also deliver fast, low-memory real-time streaming with adjustable latency. Code: \url{https://github.com/ABLingss/TideSvc} and demos: \url{https://ablingss.github.io/TideSvc-Demo/}.
\end{abstract}

\section{Introduction}

Zero-shot singing voice conversion (SVC) transforms a source singer's voice into an unseen target timbre while preserving the original lyrics, melody, and vocal expression. Unlike conversational speech, singing stretches phonetic segments across sustained vowels, vibrato, and wide pitch contours, tightly coupling linguistic content, melody, and singer identity. In bilingual Mandarin and English singing, cross-lingual phonetic differences make preserving intelligibility alongside melody and timbre even more challenging~\citep{chen2024ldm,liu2024zero,bai2026hq,zhang2025vevo2}. Practical systems must therefore preserve clear lyrics and fine pitch trajectories without allowing source identity to bleed into the target voice.

Recent zero-shot SVC systems largely follow two modeling paths, each facing a distinct limitation. Semantic-feature systems such as Seed-VC~\citep{liu2024zero} and YingMusic-SVC~\citep{chen2025yingmusic} suppress global timbre leakage well, yet often struggle to maintain tight pitch stability across sustained singing notes. Conversely, codec-based pipelines such as HQ-SVC~\citep{bai2026hq} achieve strong pitch tracking by combining all streams of a decoupled audio codec, including acoustic residuals. However, these residual streams still carry strong source-singer cues, causing source timbre leakage that is often masked by utterance-level similarity scores and becomes evident within local singing segments. Meanwhile, most high-fidelity models rely on full-utterance attention, tying synthesis quality to global context and preventing direct real-time streaming.

We present \textbf{TideSVC}, a 60M-parameter bilingual framework that addresses these limitations and supports both offline and streaming synthesis with one set of weights. Using linear speaker probing on unseen test songs (Section~\ref{sec:content}), we confirm that acoustic residuals carry hidden source identity, motivating TideSVC to retain only content features from a decoupled codec to suppress source timbre leakage. Explicit pitch conditioning guides synthesis to hold steady melodies, while auxiliary phonetic and speaker-identity supervision during training sharpens pronunciation and target identity without adding any inference cost. To support streaming without relying on full-utterance attention, TideSVC uses local frame interaction conditioned on relative pitch intervals. This keeps the context window bounded for streaming while helping maintain pitch stability across wide pitch shifts. Finally, a preference alignment stage and lightweight weight merging balance naturalness, speaker similarity, and pitch accuracy, allowing the same checkpoint to run offline or in real-time streaming with adjustable latency.

We evaluate TideSVC against seven recent baselines across Mandarin and English benchmarks, five cross-scenario stress suites, fine-grained diagnostics, real-time streaming benchmarks, and a 16-listener blind study. Our main contributions are threefold:
\begin{itemize}\setlength{\itemsep}{1pt}\setlength{\parskip}{0pt}
    \item \textbf{Unified offline and streaming framework.} We introduce TideSVC, a 60M-parameter bilingual SVC model that supports both offline synthesis and real-time streaming with one set of weights. By dropping acoustic codec residuals and avoiding full-utterance attention through local pitch-conditioned interaction, it jointly addresses local timbre leakage, pitch stability, and streaming deployment.
    \item \textbf{Strong empirical performance and flexible streaming.} Across Mandarin and English benchmarks, five stress suites, and blind human evaluations, TideSVC achieves top speaker similarity, pitch accuracy, and naturalness while sharply reducing local timbre leakage. Without retraining, the same weights also deliver fast, low-memory real-time streaming with adjustable latency.
    \item \textbf{Diagnostic analysis and design insights.} Beyond aggregate scores, our analyses explain \textit{why} current systems fail: pitch drift grows with vowel duration, local source timbre leakage spikes on wide pitch spans rather than gender mismatch alone, and short streaming windows hit a sharp latency and quality knee once buffering becomes too brief. These findings offer concrete design principles for building future bilingual and streaming SVC systems.
\end{itemize}

\section{Related Work}

\paragraph{Content and Timbre Disentanglement.}
Zero-shot voice conversion separated content from timbre via bottlenecks~\citep{qian2019autovc} or discrete quantization~\citep{van2017neural}. Self-supervised encoders~\citep{baevski2020wav2vec,hsu2021hubert,chen2022wavlm,babu2021xls} improved cross-lingual transfer yet retain speaker cues mitigated by ContentVec~\citep{qian2022contentvec} and FreeVC~\citep{li2023freevc}. Neural codecs evolved from RVQ compression~\citep{zeghidour2021soundstream,defossez2022high} to factorized subspaces~\citep{ICLR2024_86d1ab58,ju2024naturalspeech,qian2026oacodec}. Unlike FACodec SVC pipelines that sum all streams, TideSVC isolates residuals via probing and retains only content codebooks with training-only phonetic and identity supervision.

\paragraph{Zero-Shot Singing Voice Conversion.}
Neural SVC progressed from vocoders and retrieval to diffusion and flow matching~\citep{liu2021fastsvc,kim2021conditional,liu2021diffsvc,baas2023voice,choi2024dddm,guo2024vec2wav,chen2024ldm,sha2024neural,lu2024comosvc,zhang2025vevo}. Recent zero-shot systems follow two paths. Semantic-feature models using flow matching or Diffusion Transformers~\citep{lipman2022flow,peebles2023scalable,liu2024zero,ferreira2025freesvc,chen2025dafmsvc,chen2025yingmusic,zhang2025vevo2,qian2026soulx} produce smooth audio but often lose pitch stability on sustained shifted vowels. Codec hybrids led by HQ-SVC~\citep{bai2026hq} improve pitch tracking via FACodec and differentiable synthesis, yet sum all streams without cross-frame pitch interaction. TideSVC drops residuals to curb local timbre leakage and adds local pitch-conditioned interaction.

\paragraph{Streaming Conversion and Post-Training Alignment.}
Harmonic vocoders~\citep{wang2019neural,engel2020ddsp,kong2020hifi} and fast ODE samplers~\citep{song2020denoising,lu2022dpm} enabled streaming speech converters~\citep{yang2024streamvc,ning2024dualvc,zheng2026x}. Preference alignment~\citep{schulman2017proximal,rafailov2023direct,wallace2024diffusion,zhang2024speechalign,sun2025f5r,chen2025yingmusic} and weight interpolation~\citep{wortsman2022model,wortsman2022robust} further balance competing objectives without runtime cost. TideSVC unifies offline synthesis, bounded-window streaming, preference alignment, and selective weight merging in one 44.1\,kHz checkpoint.

\begin{figure*}[t]
\centering
\includegraphics[width=\linewidth]{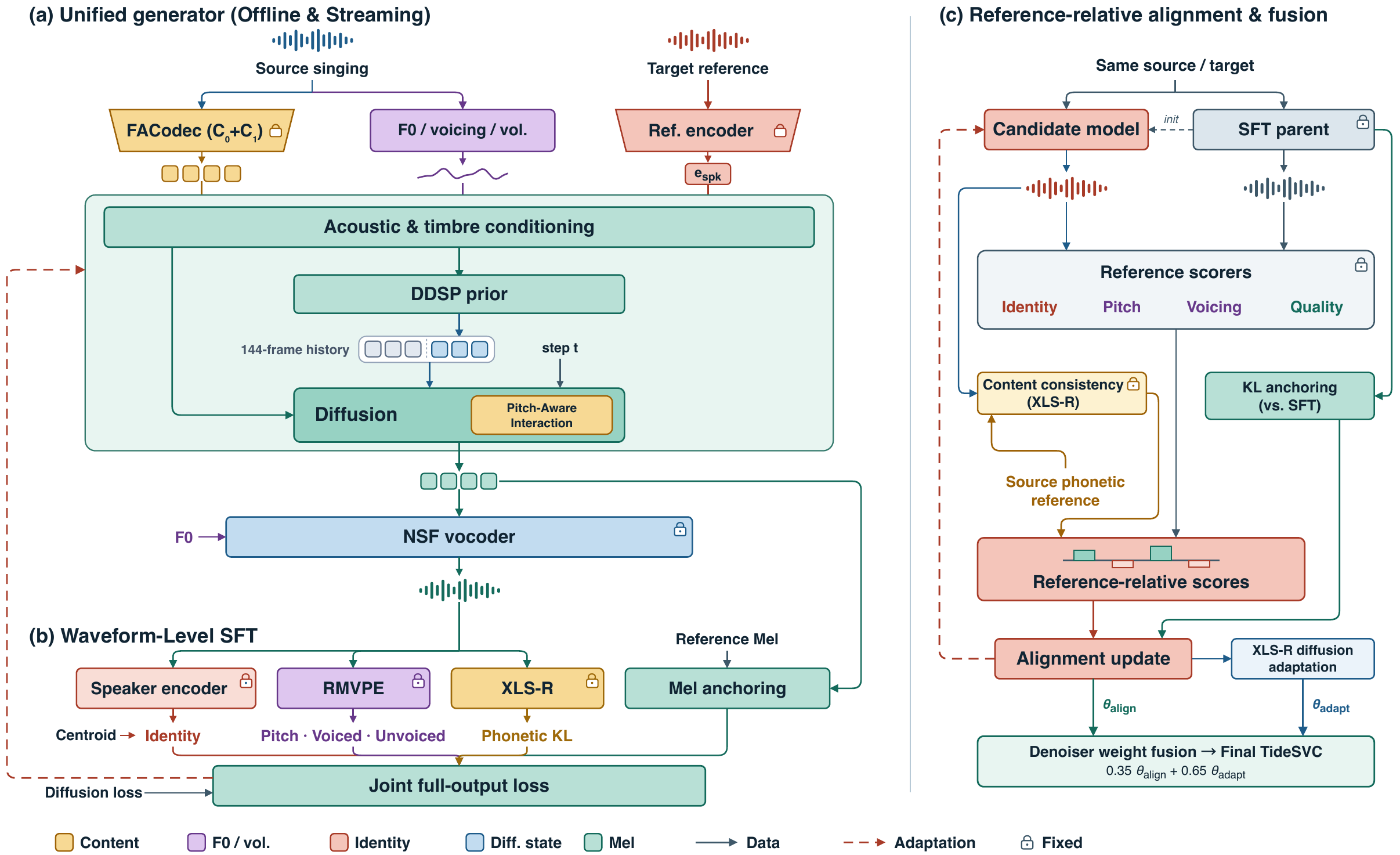}
\caption{\textbf{Overview of TideSVC.} \textbf{(a)} A single checkpoint unifies offline synthesis and streaming from FACodec content codebooks ($\mathrm{C}_0{+}\mathrm{C}_1$), source $F_0$/voicing/volume, and target embedding $e_{\mathrm{spk}}$. \textbf{(b)} Waveform SFT supervises mel, identity, pitch, and XLS-R phonetics. \textbf{(c)} Reference-relative alignment, adaptation, and denoiser fusion ($0.35/0.65$) yield the final model.}
\label{fig:overview}
\end{figure*}

\section{Method}

\subsection{System Overview}

Given source singing $x$, target reference $r$, and optional pitch shift $\Delta p$, SVC synthesizes waveform $y$ that preserves source content $\mathrm{Content}(y) \approx \mathrm{Content}(x)$, follows shifted prosody $\mathrm{Prosody}(y) \approx \mathcal{T}_{\Delta p}(\mathrm{Prosody}(x))$, and adopts target identity $\mathrm{Identity}(y) \approx \mathrm{Identity}(r)$. Figure~\ref{fig:overview} summarizes \textbf{TideSVC}, which coordinates a disentangled source interface with waveform SFT (Section~\ref{sec:content}), local pitch-aware interaction (Section~\ref{sec:pitch}), reference-relative alignment with weight fusion (Section~\ref{sec:align}), and unified offline/streaming inference (Section~\ref{sec:stream}).

\subsection{Disentangled Source-Content Interface}
\label{sec:content}

FACodec~\citep{ju2024naturalspeech} factorizes audio into six VQ codebooks: one prosody ($\mathrm{P}$), two content ($\mathrm{C}_0{+}\mathrm{C}_1$), and three acoustic residuals ($\mathrm{R}_0$--$\mathrm{R}_2$). Existing FACodec-based SVC pipelines typically sum all six codebooks ($\mathrm{P}{+}\mathrm{C}{+}\mathrm{R}$). To quantify source-singer leakage, we train a linear singer classifier on 49,586 clips from 73 singers split by unseen songs (chance 1.37\%; full protocol in Appendix~\ref{app:probe}). Held-out-song macro top-1 accuracy is only \textbf{6.4\%} for pure $F_0$ and \textbf{17.1\%} for prosody $\mathrm{P}$, rises to \textbf{38.3\%} for $\mathrm{C}_0{+}\mathrm{C}_1$, and surges to \textbf{59.3\%} for $\mathrm{R}_0$--$\mathrm{R}_2$ and \textbf{57.4\%} for $\mathrm{P}{+}\mathrm{C}{+}\mathrm{R}$ (+19.1\,pp above content alone). Because pure pitch accounts for minimal singer separability, this gap confirms that acoustic residuals carry the primary timbre leakage rather than melody cues, while $\mathrm{C}_0{+}\mathrm{C}_1$ substantially purifies the source yet still benefits from downstream speaker suppression.

Accordingly, TideSVC restricts its source interface to $\mathrm{C}_0{+}\mathrm{C}_1$, disabling $\mathrm{P}$ and $\mathrm{R}_0$--$\mathrm{R}_2$, and aligns RMVPE~\citep{wei2023rmvpe} $F_0$, voicing $u$, and loudness onto a unified frame grid. A natural alternative is replacing codec content tokens with a semantic encoder such as Whisper~\citep{radford2023robust}. However, our cross-frontend probe (on an 11-singer, 189-clip subset; Appendix~\ref{app:probe}) shows that $\mathrm{C}_0{+}\mathrm{C}_1$ leaks far less singer identity than Whisper-base (16.0\% vs.\ 28.6\%) while sharing one FACodec frontend with the target timbre encoder; training-only XLS-R phonetic supervision compensates for lower raw phonetic separability at no inference cost. During SFT, target reference $r$ enters via a frozen 256-d speaker encoder and bounded timbre branch, and the clean mel estimate $\hat{M}_0$ is decoded through the fixed differentiable NSF-HiFiGAN vocoder into $\hat{y}_0$ to optimize:
\begin{equation}
\begin{aligned}
\mathcal{L}_{\mathrm{SFT}} &= \mathcal{L}_{\mathrm{diff}} + \lambda_{\mathrm{mel}}\|\hat{M}_0 - M_{\mathrm{ref}}\|_1 \\
&\quad + \lambda_{\mathrm{id}}\big(1 - \cos(E_{\mathrm{spk}}(\hat{y}_0),\, c_r)\big) \\
&\quad + \lambda_{F_0}\mathcal{L}_{\mathrm{RMVPE}}(\hat{y}_0, F_0, u) \\
&\quad + \lambda_{\mathrm{ph}}\,\mathrm{KL}\big(P_{\mathrm{XLS}}(\hat{y}_0)\,\|\,P_{\mathrm{XLS}}(x)\big),
\end{aligned}
\label{eq:sft}
\end{equation}
where $\mathcal{L}_{\mathrm{diff}}$ is the diffusion loss, $M_{\mathrm{ref}}$ is the frame-aligned reference mel, $c_r$ is the target singer's normalized enrollment centroid, $E_{\mathrm{spk}}$ (CAM++; \citealp{wang2023cam++}) and $\mathrm{RMVPE}$ are fixed encoders, and $P_{\mathrm{XLS}}$ denotes training-only phonetic posteriors from phoneme-fine-tuned XLS-R~\citep{babu2021xls} (details in Appendix~\ref{app:suites}). Inference requires neither lyrics text nor target-singer fine-tuning.

\subsection{Relative Pitch-Aware Neighborhood Interaction}
\label{sec:pitch}

\begin{figure*}[t]
\centering
\includegraphics[width=\linewidth]{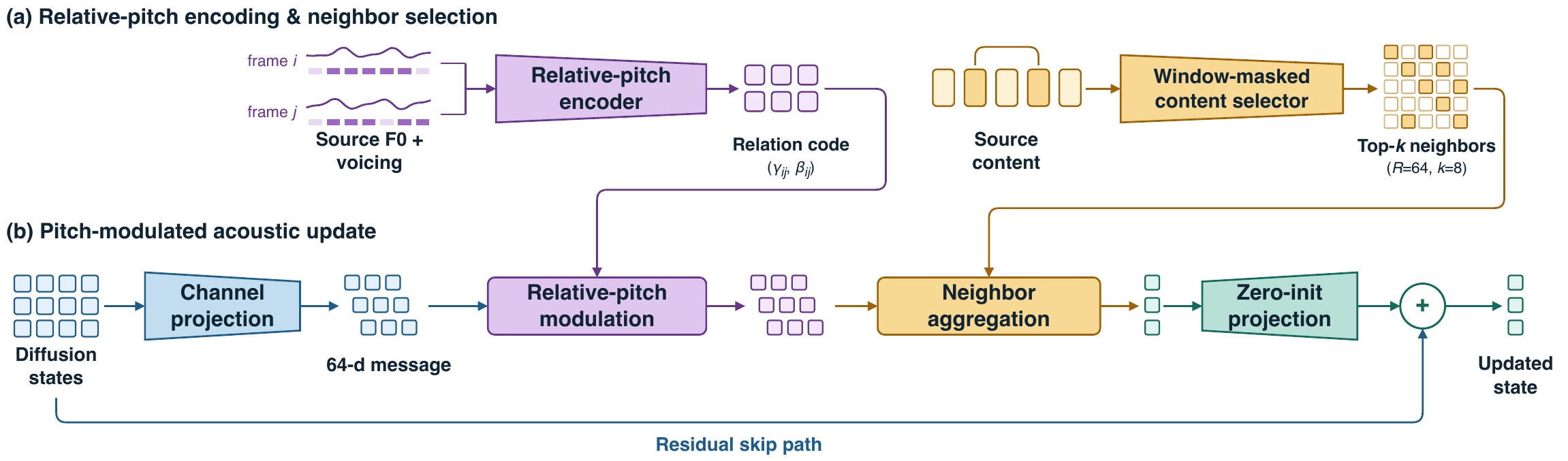}
\caption{\textbf{Relative Pitch-Aware Neighborhood Interaction} (before WaveNet layers 16 and 20). \textbf{(a)} Pairwise $F_0$/voicing produces modulations $(\gamma_{ij}, \beta_{ij})$ while a shared window mask retrieves up to $k{=}8$ neighbors ($R{=}64$). \textbf{(b)} Modulated 64-d messages are aggregated via a zero-initialized projection.}
\label{fig:pitch}
\end{figure*}

To sustain coherent formant trajectories across pitch-shifted sustained vowels using content-only tokens, without relying on frame-wise $F_0$ conditioning alone or full-utterance attention, we insert a \textbf{Relative Pitch-Aware Neighborhood Interaction} module before WaveNet residual layers 16 and 20 (Figure~\ref{fig:pitch}). Given diffusion state $z_i$, voicing $u_i \in \{0, 1\}$, and frequency $f_i$ at frame $i$, for candidate neighbor $j$ within radius $R$, we define the bounded relative log-pitch interval:
\begin{equation}
d_{ij} = \begin{cases}
\operatorname{clip}(\log_2(f_j / f_i), -4, 4)/4, & u_i u_j = 1, \\
0, & \text{otherwise.}
\end{cases}
\label{eq:relpitch}
\end{equation}
Using projected source content states $h_i$, a window boundary mask excludes positions outside the active utterance or streaming window, and we select up to $k$ content-compatible neighbors $\mathcal{N}_i$ within $|j - i| \le R$ using temperature-$T$ cosine softmax weights $w_{ij} = \operatorname{softmax}_{j \in \mathcal{N}_i}(\cos(h_i, h_j)/T)$. Concatenating log-$F_0$ of $(i, j)$, $d_{ij}$, and $(u_i, u_j)$ produces affine modulation parameters $(\gamma_{ij}, \beta_{ij})$ that modulate neighbor acoustic messages and add back via a zero-initialized projection $W_o$:
\begin{equation}
\begin{aligned}
m_{ij} &= (1 + \gamma_{ij}) \odot V z_j + \beta_{ij}, \\
z'_i &= z_i + W_o \sum_{j \in \mathcal{N}_i} w_{ij} m_{ij}.
\end{aligned}
\label{eq:update}
\end{equation}
Because neighbor retrieval shares the same window boundary mask, offline and streaming modes execute consistent window-masked local interactions with one parameter set, propagating coherent formant structure across sustained vowels and register leaps without full-utterance attention.

\subsection{Reference-Relative Alignment and Weight Fusion}
\label{sec:align}

To balance pitch/lyric sharpness against perceptual smoothness without changing inference architecture, we initialize $p_\theta$ from fixed $p_{\mathrm{SFT}}$ and define a reference-relative reward $R(y_\theta, y_{\mathrm{SFT}})$ combining FireRedASR2-AED~\citep{xu2026fireredasr2s} lyric accuracy and frame-level $F_0$/XLS-R consistency with hinge guardrails over fixed identity, pitch, voicing, and quality scorers under KL anchoring:
\begin{equation}
\max_{\theta}\;\mathbb{E}_{(x,r)}\!\left[R(y_\theta, y_{\mathrm{SFT}})\right] - \beta\,\mathrm{KL}\!\left(p_\theta \,\|\, p_{\mathrm{SFT}}\right),
\label{eq:align}
\end{equation}
To optimize Eq.~\eqref{eq:align} without differentiating through multi-step sampling, we apply frame-wise clipped PPO~\citep{schulman2017proximal} over DDIM rollouts with a single stochastic transition at a sampled step $t^*$, using SFT parent rollouts for hinge guardrails and group-normalized advantages (Appendix~\ref{app:suites}). Updating only the denoiser via closed-form KL at $t^*$ yields $\theta_{\mathrm{align}}$, and lightweight diffusion adaptation on the XLS-R-filtered bilingual pool then yields $\theta_{\mathrm{adapt}}$. Following weight-space ensembling~\citep{wortsman2022model,wortsman2022robust}, we interpolate only the WaveNet denoiser $\mathcal{W}$, anchoring conditioning and timbre routing at $\theta_{\mathrm{align}}$:
\begin{equation}
\theta_{\mathrm{final}, p} = \alpha\,\theta_{\mathrm{align}, p} + (1{-}\alpha)\,\theta_{\mathrm{adapt}, p}, \qquad p \in \mathcal{W},
\label{eq:fusion}
\end{equation}
with $\alpha{=}0.35$. Between post-training parents, $\theta_{\mathrm{align}}$ preserves perceptual quality and speaker balance, whereas $\theta_{\mathrm{adapt}}$ sharpens phonetic articulation and pitch tracking; interpolating only $\mathcal{W}$ combines both at no extra inference cost (Section~\ref{sec:ablation}).

\subsection{Unified Offline and Bounded-Context Streaming}
\label{sec:stream}

One checkpoint runs both offline synthesis and chunkwise streaming inference, denoted \textbf{TideSVC (streaming)} in experiments. Target speaker embedding $e_{\mathrm{spk}}$ is pre-computed once from reference audio and reused across chunks, so only source singing is processed online. Incoming audio is resampled incrementally and frontend features are extracted on bounded slices with right-boundary reflect padding (Appendix~\ref{app:streaming}). Each step feeds a 176-frame denoiser window (history + current: 144+32 or 164+12), while frontend/vocoder stages keep 4--8 lookahead frames and optional left overlap; Pitch-Aware Interaction reuses the offline mask and only the current chunk is vocoded.

Without retraining, the same 60M checkpoint supports two streaming operating points. The default mode advances by 32-frame chunks with 144 history frames ($T_{\mathrm{overlap}}{=}0$) and 8-frame lookahead, using an autocorrelation periodicity gate on the first chunk to emit early when stable. For tighter latency budgets, an overlap-smoothed mode emits 12-frame chunks with 8-frame overlap and 4-frame lookahead inside the same 176-frame window. Crucially, naive zero-right-context vocoding introduces edge ringing while full-block constant-power overlap-add causes phase cancellation; instead, we re-render the vocoder with short right context and blend adjacent chunks via unity-sum linear cross-fading to preserve seamless phase continuity. Following standard streaming latency decomposition~\citep{zheng2026x}, end-to-end latency is
\begin{equation}
T_{\mathrm{latency}} = T_{\mathrm{model}} + T_{\mathrm{compute}},
\label{eq:latency}
\end{equation}
where $T_{\mathrm{model}}$ is the algorithmic buffering before emitting the first chunk, equal to $T_{\mathrm{current}} + T_{\mathrm{future}}$ since left overlap reuses cached history or $T_{\mathrm{current}}$ when first-chunk gating fires, and $T_{\mathrm{compute}}$ covers online frontend extraction, denoising, and vocoding. This chunkwise design enables low-latency streaming without a fully causal architecture, trading only modest window recomputation as $T_{\mathrm{current}}$ shrinks (Section~\ref{sec:streaming_results} and Appendix~\ref{app:streaming}).

\section{Experimental Setup}

\paragraph{Model and Training.}
\label{sec:setup_model}
The core trainable generator contains \textbf{60M parameters} predicting 128-bin mel spectrograms at 44.1\,kHz using 10-step DPM-Solver++~\citep{lu2022dpm}, paired at inference with frozen FACodec, RMVPE, and NSF-HiFiGAN. All post-training hyperparameters, checkpoint selections, and the 0.35/0.65 denoiser fusion ratio were chosen on an independent 128-item development set disjoint from all test sets (full hyperparameters and suite details in Appendix~\ref{app:suites}).

\begin{table*}[t]
\centering
\footnotesize
\setlength{\tabcolsep}{3.2pt}
\renewcommand{\arraystretch}{0.89}
\begin{tabular}{lccccccc}
\toprule
\textbf{System} & \textbf{SECS $\uparrow$} & \textbf{PER (\%) $\downarrow$} & \textbf{F0 RMSE (Hz) $\downarrow$} & \textbf{RPA25 (\%) $\uparrow$} & \textbf{RPA50 (\%) $\uparrow$} & \textbf{UV-F1 (\%) $\uparrow$} & \textbf{NISQA $\uparrow$} \\
\midrule
\multicolumn{8}{l}{\textit{Mandarin singing}} \\
\textbf{TideSVC (offline)} & \textbf{0.872} & 2.28 & \textbf{1.84} & \textbf{96.3} & \textbf{98.4} & \textbf{99.3} & 4.12 \\
\textbf{TideSVC (streaming)} & 0.870 & 2.96 & 1.98 & 95.8 & 98.2 & 99.2 & 4.13 \\
HQ-SVC & 0.830 & 2.53 & 2.97 & 94.9 & 97.6 & 99.2 & 4.14 \\
YingMusic-SVC & 0.861 & 1.96 & 4.07 & 79.5 & 94.4 & 98.9 & 4.07 \\
Seed-VC (offline) & 0.856 & \textbf{1.66} & 4.53 & 78.8 & 93.8 & 98.8 & 4.11 \\
Seed-VC (streaming) & 0.859 & 2.44 & 4.33 & 79.0 & 94.1 & 98.7 & 4.13 \\
SoulX-Singer & 0.869 & 3.53 & 3.25 & 92.4 & 97.1 & 98.9 & 4.64 \\
Vevo2 & 0.851 & 4.83 & 14.54 & 42.5 & 67.4 & 96.1 & \textbf{4.76} \\
FreeSVC & 0.806 & 9.71 & 5.77 & 64.9 & 89.6 & 98.9 & 4.08 \\
NeuCoSVC & 0.859 & 44.61 & 3.80 & 93.9 & 96.9 & 99.0 & 3.93 \\
\midrule
\multicolumn{8}{l}{\textit{English singing}} \\
\textbf{TideSVC (offline)} & 0.855 & \textbf{6.89} & \textbf{1.56} & \textbf{96.5} & \textbf{98.7} & 99.3 & 4.27 \\
\textbf{TideSVC (streaming)} & \textbf{0.856} & 7.85 & 1.86 & 96.3 & 98.6 & 99.1 & 4.33 \\
HQ-SVC & 0.805 & 7.13 & 1.81 & 95.8 & 98.4 & \textbf{99.4} & 4.26 \\
YingMusic-SVC & 0.836 & 7.95 & 3.63 & 77.0 & 93.9 & 98.9 & 4.06 \\
Seed-VC (offline) & 0.840 & 8.61 & 3.52 & 77.3 & 94.3 & 98.9 & 4.12 \\
Seed-VC (streaming) & 0.844 & 9.74 & 4.01 & 77.7 & 94.4 & 98.9 & 4.17 \\
SoulX-Singer & 0.846 & 10.58 & 3.19 & 91.3 & 96.4 & 99.0 & \textbf{4.50} \\
Vevo2 & 0.833 & 15.71 & 25.58 & 37.7 & 62.9 & 95.9 & 4.47 \\
FreeSVC & 0.794 & 17.57 & 4.67 & 63.4 & 88.7 & 99.2 & 4.16 \\
NeuCoSVC & 0.824 & 58.95 & 6.95 & 92.5 & 95.9 & 98.8 & 3.72 \\
\bottomrule
\end{tabular}
\caption{Main objective comparison on the bilingual test set, split by language. TideSVC (streaming) uses the default 32-frame mode. \textbf{Bold} marks the best result per column within each language panel.}
\label{tab:main}
\end{table*}

\paragraph{Data, Benchmarks, and Metrics.}
Our bilingual training catalog contains 92,836 clips (156.7\,h: 91.1\,h Mandarin, 65.6\,h English) from OpenSinger~\citep{huang2021multi}, M4Singer~\citep{zhang2022m4singer}, OpenCpop~\citep{wang2022opencpop}, PopCS~\citep{liu2022diffsinger}, GTSinger~\citep{zhang2024gtsinger}, PopBuTFy~\citep{liu2022learning}, and Music4All~\citep{santana2020music4all}. For Music4All mixtures, we extract clean solo vocals via BS-Roformer separation~\citep{lu2024music}, PANNs vocal-purity filtering~\citep{kong2020panns}, and Whisper large-v3 / FireRedASR2-AED~\citep{xu2026fireredasr2s} dual-ASR gating, retaining 6,800 XLS-R-filtered clips for post-training. All test sets use unseen singers and songs: a \textbf{128-item bilingual test set} (96 Mandarin, 32 English; 11 source singers) and \textbf{five stress suites} totaling 795 items spanning clean vocals, cross-technique shifts, accompanied mixtures, cross-register leakage, and 7-level pitch shifts. We evaluate five axes: Whisper large-v3~\citep{radford2023robust} phoneme error rate (PER) and RMVPE pitch/voicing (F0 RMSE, RPA25/50, UV-F1); target similarity (SECS; Resemblyzer, \citealp{wan2018generalized}) and 2\,s local leakage (ECAPA2, \citealp{thienpondt2023ecapa2}; Resemblyzer); stage and component ablations; RTX~4090 efficiency; and perceptual quality via NISQA~\citep{mittag2021nisqa}, AudioBox~\citep{tjandra2025meta}, and blind listening.

\paragraph{Baselines and Subjective Protocol.}
We compare seven recent zero-shot SVC baselines using official weights and recommended presets: \textbf{HQ-SVC}~\citep{bai2026hq}, \textbf{Seed-VC} (offline and streaming)~\citep{liu2024zero}, \textbf{YingMusic-SVC}~\mbox{\citep{chen2025yingmusic}}, \textbf{SoulX-Singer}~\citep{qian2026soulx}, \textbf{Vevo2}~\citep{zhang2025vevo2}, \textbf{FreeSVC}~\citep{ferreira2025freesvc}, and \textbf{NeuCoSVC}~\citep{sha2024neural}. In our double-blind study, 16 bilingual listeners rate 16 balanced items (8 Mandarin, 8 English) across 9 anonymized systems (256 ratings/system/axis) on naturalness (NMOS), target similarity (SMOS), and singing correctness (CMOS), with 95\% clustered bootstrap CIs (Appendix~\ref{app:subj}).

\section{Results}
\label{sec:results}

\subsection{Bilingual Conversion Quality}

\begin{table*}[t]
\centering
\footnotesize
\setlength{\tabcolsep}{4pt}
\renewcommand{\arraystretch}{0.92}
\begin{tabular}{lrrrl}
\toprule
\textbf{Evaluation Benchmark \& Metric} & \textbf{HQ-SVC} & \textbf{TideSVC} & \textbf{$\Delta$ (Ours $-$ HQ)} & \textbf{95\% CI / Sig.} \\
\midrule
\multicolumn{5}{l}{\textit{Cross-register leakage audit (112 pairs, dual-enrollment 2\,s sliding windows)}} \\
ECAPA2 2\,s local window source-closer rate $\downarrow$ & 47.62\% & \textbf{26.38\%} & \textbf{$-$21.24\,pp} & $[-30.43, -11.29]$ \\
Resemblyzer 2\,s local window source-closer rate $\downarrow$ & 53.28\% & \textbf{27.48\%} & \textbf{$-$25.80\,pp} & $[-34.86, -18.65]$ \\
ECAPA2 utterance-level target-closer rate $\uparrow$ & 54.46\% & \textbf{76.79\%} & \textbf{+22.32\,pp} & $[+8.93, +37.50]$ \\
Resemblyzer utterance-level target-closer rate $\uparrow$ & 43.75\% & \textbf{77.68\%} & \textbf{+33.93\,pp} & $[+23.21, +45.54]$ \\
\midrule
\multicolumn{5}{l}{\textit{Controlled pitch-shift stability (427 items: 61 source clips $\times$ 7 shifts in $\{-12, -6, -3, 0, +3, +6, +12\}$\,st)}} \\
Absolute RPA25 across all 7 shift levels $\uparrow$ & 77.0\% & \textbf{89.8\%} & \textbf{+12.8\,pp} & 6/7 levels sig. \\
Absolute F0 RMSE across all 7 shift levels (Hz) $\downarrow$ & 31.82 & \textbf{5.96} & \textbf{$-$25.86\,Hz} & 7/7 levels sig. \\
Non-zero vs.\ zero-shift RPA25 difference-in-differences $\uparrow$ & --- & --- & \textbf{+6.58\,pp} & $[+4.86, +8.28]$ \\
\bottomrule
\end{tabular}
\caption{Paired stress audit vs.\ HQ-SVC on cross-register leakage (112 pairs) and 7-level pitch shifts (427 items, applying identical $\Delta p$ via each system's official pitch-shift interface). On Resemblyzer 2\,s leakage, TideSVC also beats Seed-VC (33.04\%) by $-$5.56\,pp $[-9.79, -0.82]$.}
\label{tab:stress}
\end{table*}

Table~\ref{tab:main} compares bilingual conversion quality across Mandarin and English singing. TideSVC (offline) achieves the strongest overall balance, leading speaker similarity and pitch accuracy in both languages. Independent non-neural Praat~\citep{boersma2001praat} pitch evaluation confirms identical RPA25 rankings: TideSVC offline leads at 95.4\% RPA25 and 40.8\,cents RMSE, ahead of streaming at 95.1\%, HQ-SVC at 94.2\%, and SoulX-Singer at 91.3\% (all 10 systems in Appendix~\ref{app:stress}). It attains the lowest language-balanced macro PER at \textbf{4.58\%}, ahead of HQ-SVC at 4.83\%, YingMusic-SVC at 4.96\%, and Seed-VC at 5.14\%, while statistically tying Seed-VC under 3:1 item weighting at 3.43\% vs.\ 3.39\%. Semantic baselines score well on Mandarin PER but degrade on pitch and English PER; HQ-SVC tracks pitch closely but trails in similarity. Although Vevo2 and SoulX-Singer score higher on speech-trained NISQA, across the nine blind-tested systems NISQA correlates more weakly with human NMOS at $\rho{=}0.60$ than lyric accuracy at $\rho{=}0.65$ or pitch accuracy at $\rho{=}0.63$. On music-aware AudioBox PQ, TideSVC reaches 7.55, surpassing SoulX-Singer at 7.49 and HQ-SVC at 7.36 while matching Vevo2 at 7.56, aligning with human naturalness in Table~\ref{tab:subj}. Sharing identical weights, TideSVC (streaming) stays close to offline pitch and similarity while outperforming Seed-VC (streaming) on identity, pitch accuracy, and English intelligibility.

\begin{table*}[t]
\centering
\footnotesize
\setlength{\tabcolsep}{4.5pt}
\renewcommand{\arraystretch}{0.89}
\begin{tabular}{lccccc}
\toprule
\textbf{Model / Ablation Variant} & \textbf{SECS $\uparrow$} & \textbf{PER (\%) $\downarrow$} & \textbf{F0 (Hz) $\downarrow$} & \textbf{RPA25 (\%) $\uparrow$} & \textbf{NISQA $\uparrow$} \\
\midrule
\multicolumn{6}{l}{\textit{Progressive training stages (main 128-item bilingual evaluation)}} \\
Base pretrained model & 0.842 & 4.85 & 2.29 & 95.3 & 4.15 \\
+ Bilingual \& Waveform SFT (ID + Pitch + XLS-R) & 0.867 & 5.26 & 1.97 & 96.0 & \textbf{4.20} \\
+ Reference-Relative Alignment ($\theta_{\mathrm{align}}$) & 0.867 & 5.20 & 1.98 & 96.2 & 4.18 \\
+ XLS-R Diffusion Adaptation ($\theta_{\mathrm{adapt}}$) & \textbf{0.868} & 4.00 & 1.82 & \textbf{96.4} & 4.13 \\
\textbf{+ Denoiser Fusion (TideSVC, 0.35/0.65)} & \textbf{0.868} & \textbf{3.43} & \textbf{1.77} & \textbf{96.4} & 4.16 \\
\midrule
\multicolumn{6}{l}{\textit{Controlled component ablations (paired $\Delta$ = Variant $-$ TideSVC in column units, pp for \%; $^*$95\% CI excludes 0)}} \\
w/o Pitch-Aware Interaction & $-$0.0003 & +0.24 & \textbf{+0.028$^*$} & \textbf{$-$0.045$^*$} & +0.002 \\
w/o Relative-Pitch Modulation (content-only) & +0.0001 & +0.10 & +0.008 & $-$0.009 & 0.000 \\
Only Layer 20 (remove Layer 16) & $-$0.0004 & +0.34 & \textbf{+0.032$^*$} & $-$0.044 & \textbf{+0.023$^*$} \\
Only Layer 16 (remove Layer 20) & 0.0000 & +0.07 & 0.000 & +0.016 & \textbf{$-$0.022$^*$} \\
0.35\,$\theta_{\mathrm{SFT}}$ + 0.65\,$\theta_{\mathrm{adapt}}$ (replace RL anchor) & +0.0002 & $-$0.13 & \textbf{+0.024$^*$} & \textbf{$-$0.069$^*$} & +0.005 \\
\bottomrule
\end{tabular}
\caption{Progressive training stages (top; 3:1 weighted over Table~\ref{tab:main}) and controlled ablations (bottom, paired $\Delta$, 11-singer bootstrap; CIs in Appendix~\ref{app:stress}; F0 = F0 RMSE).}
\label{tab:ablation}
\end{table*}

\subsection{Local Timbre Leakage and Pitch-Shift Robustness}

Auditing 2\,s windows against three unseen enrollment songs (Table~\ref{tab:stress}) tests whether utterance similarity masks transient source bleed. Against HQ-SVC, TideSVC cuts 2\,s local source-closer rate by over 21\,pp on both ECAPA2 and Resemblyzer, beats Seed-VC by \textbf{$-$5.56\,pp}, and sharply raises utterance-level target attribution, confirming genuine local leakage suppression. On the 427-item 7-level pitch-shift suite spanning $\pm 12$\,st, TideSVC cuts average F0 RMSE by 81\% relative to HQ-SVC (5.96 vs.\ 31.82\,Hz, significant on 7/7 levels), leads RPA25 on 6/7 levels (89.8\% vs.\ 77.0\%), and gains \textbf{+6.58\,pp} in relative transposition resilience.

\subsection{Ablation Study and Stage Verification}
\label{sec:ablation}

Table~\ref{tab:ablation} isolates each training stage and architectural component. Waveform SFT substantially improves speaker similarity and pitch tracking. In post-training, $\theta_{\mathrm{align}}$ serves as a pitch-preserving regularization anchor while $\theta_{\mathrm{adapt}}$ sharpens intelligibility and pitch accuracy; merging them at 0.35/0.65 beats both parents on PER and F0 RMSE while restoring NISQA, whereas replacing $\theta_{\mathrm{align}}$ with $\theta_{\mathrm{SFT}}$ significantly degrades pitch accuracy. Because explicit F0 conditioning and the DDSP prior already handle routine unshifted singing, bypassing Pitch-Aware Interaction causes a modest +0.028\,Hz drop on the main set, yet its role becomes clear under large transpositions where removal worsens $-$12\,st F0 RMSE by +0.240\,Hz (Appendix~\ref{app:stress}), with content-only aggregation falling in between. Layer~16 supports pitch and phonetic fidelity while Layer~20 safeguards quality. Across the other three stress suites in Table~\ref{tab:other3}, TideSVC leads pitch accuracy on clean vocals and $-$12\,st shifts and achieves lower F0 RMSE on mixtures, halving octave errors vs.\ HQ-SVC and beating SFT on all six seeds.

\begin{table*}[t]
\centering
\footnotesize
\setlength{\tabcolsep}{4.2pt}
\renewcommand{\arraystretch}{0.88}
\begin{tabular}{llccccc}
\toprule
\textbf{System} & \textbf{Mode} & \textbf{RTF $\downarrow$} & \textbf{$T_{\mathrm{model}}$ (ms) $\downarrow$} & \textbf{$T_{\mathrm{compute}}$ (ms) $\downarrow$} & \textbf{Cold E2E (ms) $\downarrow$} & \textbf{VRAM (GiB) $\downarrow$} \\
\midrule
\textbf{TideSVC (streaming, 32f)} & Streaming & \textbf{0.035} & 371.5 & 10.1 & 450.3 & 0.68 \\
\textbf{TideSVC (streaming, 12f)} & Streaming & 0.070 & \textbf{185.8} & \textbf{8.5} & \textbf{232.3} & \textbf{0.66} \\
Seed-VC (streaming) & Streaming & 0.207 & --- & --- & 1,201.5 & 2.29 \\
\midrule
\textbf{TideSVC (offline)} & Offline & 0.073 & --- & --- & \textbf{441.5} & 1.66 \\
FreeSVC & Offline & 0.104 & --- & --- & 618.7 & 1.26 \\
HQ-SVC & Offline & 0.161 & --- & --- & 940.4 & 1.37 \\
Seed-VC (offline) & Offline & 0.177 & --- & --- & 1,028.9 & 2.30 \\
Vevo2 & Offline & 0.210 & --- & --- & 1,234.1 & 5.42 \\
SoulX-Singer & Offline & 0.275 & --- & --- & 1,594.3 & 2.05 \\
YingMusic-SVC & Offline & 0.304 & --- & --- & 1,763.4 & 2.28 \\
NeuCoSVC & Offline & 0.502 & --- & --- & 3,011.9 & 2.40 \\
\bottomrule
\end{tabular}
\caption{RTX~4090 efficiency on the 128-item test set. Streaming $T_{\mathrm{model}}$ (median) and $T_{\mathrm{compute}}$ follow Eq.~\eqref{eq:latency}; Cold E2E is mean first-chunk (streaming) or full-file (offline) time with I/O.}
\label{tab:efficiency}
\end{table*}

\subsection{Streaming Efficiency and Latency}
\label{sec:streaming_results}

Table~\ref{tab:efficiency} reports RTX~4090 efficiency under Eq.~\eqref{eq:latency}. With fixed 176-frame shapes enabling full CUDA-graph capture, default 32-frame TideSVC (streaming) runs \textbf{2.1$\times$} faster with \textbf{59.2\%} less VRAM than offline TideSVC and 3.0$\times$ to 14.4$\times$ lower RTF than offline baselines. It reaches \textbf{381.6\,ms} median warm latency and 450.3\,ms cold latency (2.7$\times$ faster than Seed-VC streaming), passing all 128/128 artifact-free checks. Without retraining, switching to the 12-frame overlap-smoothed mode halves buffering to \textbf{185.8\,ms}, yielding \textbf{194.3\,ms} warm latency and \textbf{232.3\,ms} cold latency at 0.070 RTF and 0.66\,GiB VRAM. Under matched seeds, this low-latency mode preserves quality closely (SECS 0.865 vs.\ 0.866, NISQA 4.16 vs.\ 4.19, RPA25 95.7\% vs.\ 95.9\%).

\subsection{Subjective Evaluation}

\begin{table}[t]
\centering
\footnotesize
\setlength{\tabcolsep}{4.5pt}
\renewcommand{\arraystretch}{0.89}
\begin{tabular}{lccc}
\toprule
\textbf{System} & \textbf{NMOS $\uparrow$} & \textbf{SMOS $\uparrow$} & \textbf{CMOS $\uparrow$} \\
\midrule
\textbf{TideSVC (offline)} & \textbf{3.793} & \textbf{3.453} & 4.180 \\
\textbf{TideSVC (streaming)} & 3.543 & 3.449 & 4.031 \\
\midrule
HQ-SVC & 3.668 & 3.305 & \textbf{4.211} \\
SoulX-Singer & 3.555 & 3.320 & 3.672 \\
Vevo2 & 3.438 & 3.148 & 3.527 \\
Seed-VC (streaming) & 2.988 & 3.340 & 4.035 \\
YingMusic-SVC & 2.879 & 3.164 & 3.934 \\
NeuCoSVC & 2.273 & 2.406 & 3.027 \\
FreeSVC & 1.961 & 2.262 & 3.156 \\
\bottomrule
\end{tabular}
\caption{Blind listening study with 16 listeners rating 16 balanced items per system; CIs in Appendix~\ref{app:subj}.}
\label{tab:subj}
\end{table}

Table~\ref{tab:subj} summarizes our 16-listener blind study. TideSVC (offline) ranks first in naturalness (NMOS), significantly beating all seven competitors. Offline and streaming tie atop mean SMOS and statistically tie the top baselines on routine items, while wider identity separation appears under pitch shifts in our 2\,s leakage audit. On singing correctness (CMOS), TideSVC (offline) significantly exceeds every baseline except HQ-SVC (statistically tied). Item-clustered bootstrap confirms identical rankings, with TideSVC (streaming) beating Seed-VC (streaming) by +0.555 NMOS and +0.109 SMOS.

\subsection{Diagnostic Analysis}
\label{sec:diag}

\begin{table}[t]
\centering
\footnotesize
\setlength{\tabcolsep}{2.2pt}
\renewcommand{\arraystretch}{0.89}
\begin{tabular}{lccc}
\toprule
\multicolumn{4}{l}{\textit{Panel A: Sustained vowels ($\ge$200\,ms) \& EN clusters}} \\
\textbf{System} & \textbf{F0 $\downarrow$} & \textbf{RPA25 $\uparrow$} & \textbf{Cluster PER $\downarrow$} \\
\midrule
\textbf{TideSVC (offline)} & \textbf{0.95} & \textbf{99.1} & \textbf{4.60} \\
HQ-SVC & 5.25 & 98.3 & \textbf{4.60} \\
YingMusic-SVC & 3.61 & 83.2 & 6.69 \\
Seed-VC (offline) & 3.88 & 83.3 & 7.95 \\
\midrule
\multicolumn{4}{l}{\textit{Panel B: 2\,s local leakage (Resemblyzer, \% $\downarrow$) by pitch span}} \\
\textbf{System} & \textbf{$<$3\,st} & \textbf{3--6\,st} & \textbf{$>$6\,st} \\
\midrule
\textbf{TideSVC (offline)} & \textbf{13.5} & \textbf{17.6} & \textbf{40.0} \\
HQ-SVC & 44.3 & 65.3 & 54.8 \\
YingMusic-SVC & 17.6 & 28.3 & 43.4 \\
Seed-VC (offline) & 16.5 & 25.0 & 46.5 \\
\bottomrule
\end{tabular}
\caption{Diagnostics on sustained vowels (F0 RMSE in Hz, RPA25 in \%) and English clusters (PER in \%, Panel~A) and 2\,s local leakage by pitch span (Panel~B).}
\label{tab:diag}
\end{table}

\paragraph{Pitch drift on sustained vowels.}
Using MMS forced alignment~\citep{pratap2024scaling}, we isolate sustained vowels ($\ge$200\,ms) and English consonant clusters (Table~\ref{tab:diag}, Panel~A). Semantic baselines drift sharply as vowel duration grows (3.61--3.88\,Hz F0 RMSE, 83.2--83.3\% RPA25) and blur English clusters, while HQ-SVC retains large outliers (5.25\,Hz). TideSVC achieves \textbf{0.95\,Hz} F0 RMSE and \textbf{99.1\%} RPA25 with flat drift past 400\,ms and matches the lowest cluster PER.

\paragraph{Wide pitch spans drive local timbre leakage.}
Stratifying the 112 cross-register pairs by pitch span (Table~\ref{tab:diag}, Panel~B) shows wide spans ($>$6\,st) drive sharp 2\,s leakage jumps (+25.8--30.0\,pp on TideSVC, YingMusic-SVC, and Seed-VC; HQ-SVC already exceeds 44\% below 3\,st), far exceeding the small same- vs.\ cross-gender gap. Large transpositions expose residual source vocal-tract cues outside the target register, yet removing residuals keeps TideSVC lowest in every bucket.

\paragraph{Buffering knee in bounded streaming.}
Sweeping chunk sizes below 12 frames inside the 176-frame window (Appendix~\ref{app:streaming}) reveals a buffering knee near 186\,ms. While 5--7\,Hz vibrato depth stays at 94--95\%, shrinking below 12 frames degrades sustained-vowel pitch and raises RTF from 0.035 to 0.070 at 12 frames and 0.099 at 8 frames; the 12-frame knee captures most of the latency gain without retraining.

\section{Conclusion}

We presented \textbf{TideSVC}, a compact 60M bilingual SVC framework unifying offline and real-time streaming synthesis in one checkpoint. Dropping codec residuals and combining explicit pitch conditioning, training-only phonetic and speaker supervision, local pitch-conditioned interaction, preference alignment, and denoiser fusion delivers top speaker similarity, pitch accuracy, naturalness, and streaming efficiency while curbing local timbre leakage across bilingual, stress, and blind tests.

\section*{Limitations}

Restricting source inputs to content codebooks suppresses local source timbre leakage, yet can occasionally reduce fine articulation or intelligibility in soft-voiced passages and rapid transitions. In addition, our current training and evaluation focus on Mandarin and English singing; extending the framework to broader multilingual repertoires remains future work.

\section*{Ethical Considerations}

High-fidelity singing voice conversion aids authorized music production and vocal accessibility research, but poses risks of unauthorized voice cloning and synthetic media misuse. Our release is restricted to non-commercial academic use; users must obtain lawful authorization and performer consent for source and target voices, disclose synthetic outputs, and are encouraged to employ audio watermarking or speaker-verification opt-out safeguards. All public corpora and the vocal-separated Music4All research subset are used solely for training and evaluation, and no copyrighted source recordings or separated vocals are redistributed. All 16 listeners were informed of the study's purpose and evaluation procedures, participated voluntarily with informed consent under standard academic listening-test protocols, and rated fully anonymized outputs with participant metadata stripped.

\bibliography{references}

\appendix

\section{Speaker and Cross-Frontend Probes}
\label{app:probe}

\begin{figure}[t]
\centering
\includegraphics[width=0.90\linewidth]{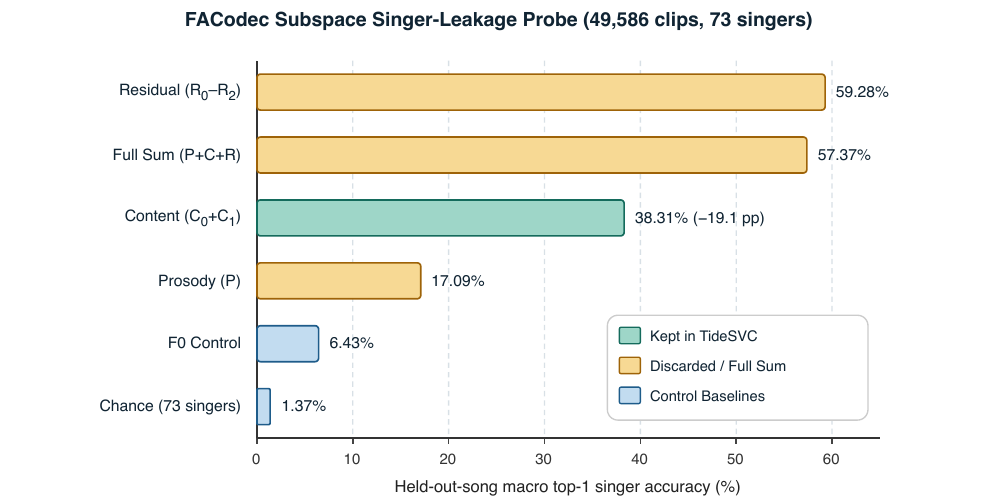}
\caption{Linear singer-identification probe across FACodec subspaces on unseen songs (49,586 clips, 73 singers, 3-seed mean).}
\label{fig:app_probe}
\end{figure}

To identify where source-singer identity resides in FACodec~\citep{ju2024naturalspeech}, we pool native 1,024-d quantized vectors over 49,586 singing clips from 73 singers split by unseen songs, holding out complete songs until at least 20\% of each singer's clips appear in the test split, and train class-weighted linear classifiers across three seeds. Figure~\ref{fig:app_probe} shows that acoustic residuals $\mathrm{R}_0$--$\mathrm{R}_2$ dominate source-singer identification well above content tokens $\mathrm{C}_0{+}\mathrm{C}_1$, while pure $F_0$ and prosody $\mathrm{P}$ remain low against the 1.37\% chance baseline. Removing residuals eliminates the main leakage carrier, and Eq.~\eqref{eq:sft} waveform identity supervision suppresses the remaining speaker cues.

Table~\ref{tab:app_frontend} compares 256-d FACodec $\mathrm{C}_0{+}\mathrm{C}_1$ against 512-d Whisper-base last hidden states on 189 held-out singing clips from 11 singers. $\mathrm{C}_0{+}\mathrm{C}_1$ keeps singer identification near the 16.8\% majority baseline while jointly providing content and target timbre embeddings in one forward pass (14.9\,ms per 4\,s clip in uncompiled FP16 on RTX~4090); training-only XLS-R phonetic supervision compensates for its lower raw phonetic linear separability at no inference cost.

\begin{table}[t]
\centering
\footnotesize
\setlength{\tabcolsep}{6pt}
\renewcommand{\arraystretch}{0.90}
\begin{tabular}{lccc}
\toprule
\textbf{Frontend} & \textbf{Dim} & \textbf{ID $\downarrow$} & \textbf{Phone $\uparrow$} \\
\midrule
FACodec $\mathrm{C}_0{+}\mathrm{C}_1$ & 256 & \textbf{16.0\%} & 47.9\% \\
Whisper-base & 512 & 28.6\% & \textbf{55.6\%} \\
\bottomrule
\end{tabular}
\caption{Cross-frontend linear probe on 189 held-out singing clips (11 singers; majority baseline 16.8\%; ID = singer-identification accuracy, Phone = linear phoneme accuracy).}
\label{tab:app_frontend}
\end{table}

\section{Model, Training, and Baseline Settings}
\label{app:suites}

Table~\ref{tab:app_hparams} summarizes the core generator architecture, alignment hyperparameters, and runtime optimizations. Synthesis uses the same frozen 44.1\,kHz NSF-HiFiGAN vocoder as HQ-SVC. The base pretrained model is our 60M content-only DDSP and WaveNet generator pretrained on the same 156.7\,h bilingual catalog, with FACodec tokens linearly aligned to the 86.1\,Hz mel grid. In Eq.~\eqref{eq:sft}, $M_{\mathrm{ref}}$ is the ground-truth source mel under same-singer reconstruction or the frozen prior-stage mel under cross-singer fine-tuning, and the 256-d target timbre encoder is distinct from the CAM++ encoder used for waveform identity supervision. During reference-relative alignment, only the WaveNet denoiser is updated while conditioning modules and the SFT parent remain fixed. Each source/target pair generates $G{=}8$ candidate 512-frame rollouts sharing initial noise with one stochastic DDIM step ($\eta{=}0.35$) at a sampled non-terminal step $t^*$ and 4 reference rollouts from the SFT parent. Hinge guardrail penalties against the 4-rollout SFT reference mean $a$ (tolerances: $0.003$ Resemblyzer SECS, $0.003$ RPA25, $0.002$ UV-F1, $1.06\times$ F0 RMSE ratio, $0.15/4$ NISQA) combine with FireRedASR2-AED lyric accuracy, distinct from the Whisper large-v3 evaluator, into $A_{\mathrm{utt}} = z(-\mathrm{PER} - \sum \mathrm{penalties})$ and frame-level $A = A_{\mathrm{utt}} + 0.30\,z(-|\Delta F_0| u) + 0.30\,z(\cos(h_{\mathrm{XLS}}(\hat{y}), h_{\mathrm{XLS}}(x)))$ for frame-wise clipped PPO ($\epsilon{=}0.2$, 2 epochs) with Gaussian KL anchoring ($\beta{=}0.015$). Diffusion adaptation ($\theta_{\mathrm{adapt}}$) runs 3,000 steps across 8 GPUs with batch size 32, 3.0\,s segments, LoRA rank 32, and LR $2{\times}10^{-5}$ / $3{\times}10^{-5}$ on the 6,800-clip bilingual pool with $\ge$5\,st cross-singer pitch gaps, while RL alignment runs 500 steps. On the independent 128-item development set, sweeping $\alpha \in \{1.00, 0.65, 0.35, 0.00\}$ yields 3.878 NISQA and 7.87\% Macro PER at $\alpha{=}0.65$ and peaks at 3.880 NISQA and 7.78\% Macro PER at $\alpha{=}0.35$ (from 7.94\%).

\begin{table}[t]
\centering
\footnotesize
\setlength{\tabcolsep}{3pt}
\renewcommand{\arraystretch}{0.90}
\begin{tabular}{@{}l p{5.0cm}@{}}
\toprule
\textbf{Component} & \textbf{Configuration} \\
\midrule
Generator & 60M trainable; DDSP + 20-layer 512-ch WaveNet \\
Audio / Mel & 44.1\,kHz mono, hop 512 (86.1\,Hz), 128 mel bins \\
Sampler & 10-step DPM-Solver++ on 100-step grid \\
Pitch-Aware & Layers 16 \& 20; $R{=}64$, $k{=}8$, $T{=}0.1$, 64-d msg \\
Phonetic & Frozen \texttt{wav2vec2-xlsr-53-espeak-cv-ft} \\
RL align. & 512f rollouts, $G{=}8$, $\eta{=}0.35$, $\epsilon{=}0.2$, $\beta{=}0.015$ \\
LR / EMA & Peak LR $1.5{\times}10^{-6}$, EMA decay $0.992$ \\
Runtime & FP16 RMVPE, compiled codec/vocoder, Triton ODE \\
\bottomrule
\end{tabular}
\caption{Key architectural, post-training, and runtime optimization settings for TideSVC.}
\label{tab:app_hparams}
\end{table}

Table~\ref{tab:app_baselines} lists the official open-source repositories and inference presets used for all seven baseline families.

\begin{table}[t]
\centering
\footnotesize
\setlength{\tabcolsep}{3pt}
\renewcommand{\arraystretch}{0.90}
\begin{tabular}{@{}l p{4.6cm}@{}}
\toprule
\textbf{Baseline} & \textbf{Official Source \& Inference Preset} \\
\midrule
HQ-SVC & Official DDSP + diffusion checkpoint \\
Seed-VC & \texttt{Plachtaa/seed-vc}, 50-step offline \& streaming \\
YingMusic-SVC & \texttt{GiantAILab/YingMusic-SVC} official release \\
SoulX-Singer & Official zero-shot SVC inference path \\
Vevo2 & Official FM-only SVC preset \\
FreeSVC & Official released zero-shot checkpoint \\
NeuCoSVC & Official released neural concatenative path \\
\bottomrule
\end{tabular}
\caption{Official baseline sources and inference presets.}
\label{tab:app_baselines}
\end{table}

\section{Training Data and Evaluation Suites}
\label{app:data}

\begin{figure}[t]
\centering
\includegraphics[width=0.86\linewidth]{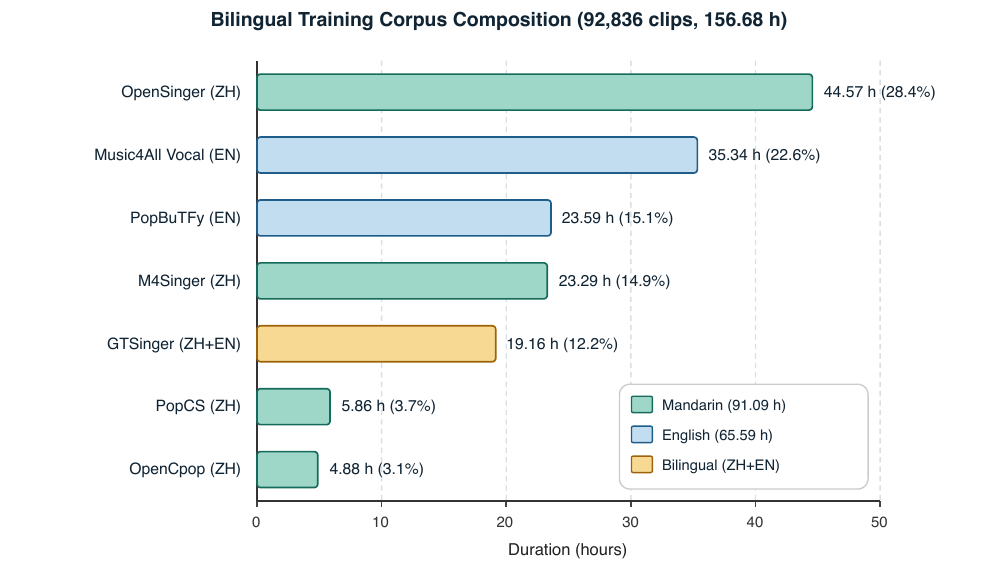}
\caption{Corpus-level duration and language breakdown of the 156.68-hour bilingual training catalog (92,836 clips).}
\label{fig:app_corpus}
\end{figure}

Figure~\ref{fig:app_corpus} shows the corpus breakdown of our 92,836-clip (156.68\,h) training catalog. Clips shorter than 2.1\,s, missing pitch/codec features, or dominated by silence are discarded. For Music4All mixtures, we separate vocals with BS-Roformer~\citep{lu2024music} on 44.1\,kHz stereo 8\,s chunks, filter instrumental bleed and choirs with PANNs~\citep{kong2020panns}, and enforce Whisper large-v3 and FireRedASR2-AED~\citep{xu2026fireredasr2s} dual-ASR agreement (cross-PER $\le$12\%, cross-WER $\le$20\%). The post-training pool selects 8,000 quality-gated 4--14\,s clips and retains the top 85\% (6,800 clips, 11.34\,h) by XLS-R consistency. Table~\ref{tab:suites} details all evaluation suites.

\begin{table*}[t]
\centering
\footnotesize
\setlength{\tabcolsep}{3.5pt}
\renewcommand{\arraystretch}{0.88}
\begin{tabular}{lrll}
\toprule
\textbf{Evaluation Set} & \textbf{Items} & \textbf{Source Corpora} & \textbf{Primary Diagnostic Role} \\
\midrule
Main bilingual test set & 128 & OpenSinger (59), M4Singer (37), PopBuTFy (32) & Matched 10-system \& efficiency panel \\
\midrule
Clean bilingual vocals & 128 & OpenSinger (64), GTSinger (64) & Balanced clean bilingual vocals \\
Cross-technique \& shift & 64 & OpenSinger $\times$ GTSinger refs (0 / $-$12\,st) & Cross-technique \& $-$12-semitone shift \\
Accompanied mixtures & 64 & Multitrack lead vocals \& 0\,dB mixtures (64 clips) & Accompaniment robustness \\
Cross-register leakage & 112 & M4Singer (64), OpenSinger (48; 4 gender pairs) & 2\,s dual-enrollment leakage audit \\
Controlled pitch shift & 427 & 61 clips (M4Singer/OpenSinger/PopBuTFy) $\times$ 7 & 7-level ($\pm 12,\pm 6,\pm 3,0$\,st) \\
\midrule
\textbf{Cross-scenario total} & \textbf{795} & Five stress suites combined & Multi-scenario \& 6-seed stability \\
\bottomrule
\end{tabular}
\caption{Composition of the main 128-item bilingual test set and five cross-scenario stress suites (795 items).}
\label{tab:suites}
\end{table*}

\section{Extended Ablations and Stress Benchmarks}
\label{app:stress}

\begin{table*}[t]
\centering
\footnotesize
\setlength{\tabcolsep}{4pt}
\renewcommand{\arraystretch}{0.88}
\begin{tabular}{lcccccccc}
\toprule
 & \multicolumn{3}{c}{\textbf{Clean Bilingual (128)}} & \multicolumn{3}{c}{\textbf{Cross-Tech.\ \& $-$12\,st (64)}} & \multicolumn{2}{c}{\textbf{Accompanied Mix.\ (64)}} \\
\cmidrule(lr){2-4}\cmidrule(lr){5-7}\cmidrule(lr){8-9}
\textbf{System (Offline)} & \textbf{SECS $\uparrow$} & \textbf{F0 $\downarrow$} & \textbf{RPA25 $\uparrow$} & \textbf{SECS $\uparrow$} & \textbf{F0 $\downarrow$} & \textbf{RPA25 $\uparrow$} & \textbf{F0 $\downarrow$} & \textbf{RPA25 $\uparrow$} \\
\midrule
\textbf{TideSVC (offline)} & 0.878 & \textbf{1.92} & \textbf{96.0} & \textbf{0.810} & \textbf{1.62} & \textbf{93.6} & \textbf{15.60} & 61.1 \\
HQ-SVC & 0.877 & 2.26 & 95.2 & 0.790 & 5.55 & 92.5 & 17.46 & \textbf{64.0} \\
YingMusic-SVC & \textbf{0.884} & 3.74 & 80.1 & \textbf{0.810} & 5.62 & 69.2 & 20.72 & 41.8 \\
Seed-VC (offline) & 0.878 & 3.80 & 79.4 & 0.803 & 5.57 & 66.1 & 21.93 & 41.0 \\
NeuCoSVC & 0.874 & 3.55 & 94.0 & 0.790 & 4.37 & 92.0 & 56.08 & 40.5 \\
FreeSVC & 0.828 & 5.63 & 63.4 & 0.788 & 7.74 & 50.7 & 36.40 & 25.0 \\
\bottomrule
\end{tabular}
\caption{Offline cross-scenario stress benchmarks across the remaining three suites in Table~\ref{tab:suites} (F0 denotes F0 RMSE in Hz; RPA25 in \%).}
\label{tab:other3}
\end{table*}

Under a single fixed inference seed on the 128-item test set, 11-singer cluster bootstrap 95\% CIs (10,000 resamples) confirm the statistical significance marked in Table~\ref{tab:ablation}: bypassing Pitch-Aware Interaction significantly degrades F0 RMSE ($[+0.012, +0.043]$\,Hz) and RPA25 ($[-0.106, -0.001]$\,pp) on the main set, and worsens $-$12\,st F0 RMSE by $+0.240$\,Hz ($[+0.063, +0.495]$) with significant RPA25 drops across 0/+3/+6/+12\,st ($-0.071$ to $-0.135$\,pp) on the 427-item pitch-shift suite, whereas content-only aggregation produces smaller shifts. Removing Layer~16 significantly worsens F0 RMSE while slightly raising NISQA; removing Layer~20 significantly lowers NISQA with no pitch gain; and replacing the alignment anchor $\theta_{\mathrm{align}}$ with $\theta_{\mathrm{SFT}}$ significantly degrades both F0 RMSE and RPA25. Across six independent inference seeds on the 795-item stress suites, TideSVC beats SFT on all 6/6 seeds for AudioBox perceptual quality~\citep{tjandra2025meta}, RPA25, RPA50, and loudness consistency (cross-seed correlation $r > 0.99$). On the 128-item main set, paired 11-singer bootstrap confirms TideSVC offline and Seed-VC offline tie on 3:1 item-weighted PER at +0.036\,pp with 95\% CI $[-1.13, +1.24]$\,pp. Full 10-system independent Praat RPA25 and cents RMSE are: TideSVC offline 95.4\%/40.8, TideSVC streaming 95.1\%/41.1, HQ-SVC 94.2\%/42.1, NeuCoSVC 93.0\%/52.7, SoulX-Singer 91.3\%/50.3, YingMusic-SVC 79.6\%/51.2, Seed-VC streaming 79.3\%/46.7, Seed-VC offline 78.8\%/47.8, FreeSVC 64.5\%/52.5, and Vevo2 41.4\%/155.7.

Table~\ref{tab:app_shift} summarizes the 427-item 7-level pitch-shift suite, where only the $-$12\,st RPA25 difference crosses zero at $+1.49$\,pp. Table~\ref{tab:other3} reports the remaining three offline stress suites. On accompanied mixtures, TideSVC achieves lower F0 RMSE and halves octave error (0.60\% vs.\ 1.21\%) while showing lower raw RPA25 solely because it outputs unvoiced frames more conservatively under heavy accompaniment (11.5\% vs.\ 5.7\%); conditioned on jointly voiced frames, TideSVC attains higher $\le$25-cent accuracy (73.2\% vs.\ 71.4\%).

\begin{table}[t]
\centering
\footnotesize
\setlength{\tabcolsep}{2.5pt}
\renewcommand{\arraystretch}{0.88}
\begin{tabular}{lccc}
\toprule
\textbf{7-Level Metric} & \textbf{HQ-SVC} & \textbf{TideSVC} & \textbf{Sig.} \\
\midrule
F0 RMSE (Hz) $\downarrow$ & 14.40--54.88 & \textbf{2.50--15.32} & 7/7 \\
Octave err.\ (\%) $\downarrow$ & 0.405--2.018 & \textbf{0.003--0.506} & 7/7 \\
RPA25 (\%) $\uparrow$ & 73.0--86.0 & \textbf{78.7--93.7} & 6/7 \\
\bottomrule
\end{tabular}
\caption{Per-level range and significance across all seven pitch shifts ($\pm 12, \pm 6, \pm 3, 0$\,st; 427 items on 61 cross-register clips, where octave jumps drive HQ-SVC's high Hz RMSE).}
\label{tab:app_shift}
\end{table}

\section{Streaming Operating Points and Engineering Progression}
\label{app:streaming}

Table~\ref{tab:app_eng} traces our progressive inference-only streaming optimizations on the same frozen 60M checkpoint and RTX~4090 GPU. Moving from unoptimized FP32 (0.365 RTF) to bounded frontend slices (incremental \texttt{soxr}, 52-frame FACodec, 2.6\,s history-sliced, reflect-padded RMVPE on dual CUDA streams) with CUDA graphs cuts RTF 5.7$\times$ to 0.064 and buffering to 464.4\,ms (1.66\,GiB VRAM). Adding compiled FP16 inference, a fused Triton DPM-Solver++, removal of training-only buffers, and first-chunk periodicity gating (triggering early emission on 87/128 clips) further reduces RTF to 0.035, $T_{\mathrm{compute}}$ to 10.1\,ms, median $T_{\mathrm{model}}$ to 371.5\,ms, and peak VRAM to 0.68\,GiB.

\begin{table*}[t]
\centering
\footnotesize
\setlength{\tabcolsep}{4pt}
\renewcommand{\arraystretch}{0.90}
\begin{tabular}{lcccc}
\toprule
\textbf{Streaming Engine Stage (Frozen 60M, RTX~4090)} & \textbf{RTF $\downarrow$} & \textbf{$T_{\mathrm{model}}$ (ms) $\downarrow$} & \textbf{$T_{\mathrm{compute}}$ (ms) $\downarrow$} & \textbf{VRAM (GiB) $\downarrow$} \\
\midrule
Unoptimized FP32 baseline (full frontend, 32f) & 0.365 & 743.0 & --- & --- \\
+ Bounded frontend slices \& CUDA graphs & 0.064 & 464.4 & 17.9 & 1.66 \\
+ FP16 compile, fused ODE \& first-chunk gating (32f) & \textbf{0.035} & 371.5 & 10.1 & 0.68 \\
+ 12-frame overlap-smoothed chunking (same engine) & 0.070 & \textbf{185.8} & \textbf{8.5} & \textbf{0.66} \\
\bottomrule
\end{tabular}
\caption{Progressive streaming runtime optimizations on the 128-item test set (RTX~4090; inference-only optimizations without retraining). Bounded-window graph execution similarly reduces offline RTF from 0.187 to 0.073.}
\label{tab:app_eng}

\vspace{-2pt}
\setlength{\tabcolsep}{3.5pt}
\renewcommand{\arraystretch}{0.89}
\begin{tabular}{lcccccccc}
\toprule
\textbf{Streaming Mode} & \textbf{$T_{\mathrm{model}}$ $\downarrow$} & \textbf{$T_{\mathrm{comp}}$ $\downarrow$} & \textbf{RTF $\downarrow$} & \textbf{SECS $\uparrow$} & \textbf{F0 $\downarrow$} & \textbf{RPA25 $\uparrow$} & \textbf{NISQA $\uparrow$} & \textbf{Clean $\uparrow$} \\
\midrule
32f (gating ON, default) & 371.5 & 10.1 & \textbf{0.035} & \textbf{0.866} & \textbf{1.96} & \textbf{95.9} & \textbf{4.19} & \textbf{128/128} \\
32f (gating OFF) & 464.4 & 10.1 & 0.035 & \textbf{0.866} & \textbf{1.96} & \textbf{95.9} & \textbf{4.19} & 127/128 \\
12f overlap (O8/F4, low-lat.) & 185.8 & \textbf{8.5} & 0.070 & 0.865 & 2.08 & 95.7 & 4.16 & 126/128 \\
8f overlap (O4/F8, gate) & \textbf{92.9} & 8.8 & 0.099 & 0.863 & 2.39 & 95.1 & 4.15 & 127/128 \\
\bottomrule
\end{tabular}
\caption{Matched-seed chunk sweep inside the 176-frame window on RTX~4090 (128 items; $T_{\mathrm{model}}$ = median first-chunk buffer: $T_{\mathrm{curr}}$ with gating, $T_{\mathrm{curr}}{+}T_{\mathrm{fut}}$ for 12f; $T_{\mathrm{comp}}$ in ms; F0 RMSE in Hz; RPA25 in \%; O/F = overlap/lookahead; Clean = zero-clip/click).}
\label{tab:app_stream}
\end{table*}

\begin{table*}[t]
\centering
\footnotesize
\setlength{\tabcolsep}{6pt}
\renewcommand{\arraystretch}{0.90}
\begin{tabular}{lccc}
\toprule
\textbf{TideSVC (offline) vs.} & \textbf{$\Delta$ NMOS [95\% CI]} & \textbf{$\Delta$ SMOS [95\% CI]} & \textbf{$\Delta$ CMOS [95\% CI]} \\
\midrule
vs.\ TideSVC (streaming) & \textbf{+0.250} $[+0.062, +0.457]$ & +0.004 $[-0.145, +0.148]$ & \textbf{+0.148} $[+0.051, +0.250]$ \\
vs.\ HQ-SVC & \textbf{+0.125} $[+0.023, +0.230]$ & +0.148 $[-0.055, +0.297]$ & $-$0.031 $[-0.113, +0.039]$ \\
vs.\ SoulX-Singer & \textbf{+0.238} $[+0.070, +0.414]$ & +0.133 $[-0.008, +0.281]$ & \textbf{+0.508} $[+0.211, +0.840]$ \\
vs.\ Vevo2 & \textbf{+0.355} $[+0.145, +0.578]$ & \textbf{+0.305} $[+0.156, +0.465]$ & \textbf{+0.652} $[+0.426, +0.926]$ \\
vs.\ Seed-VC (streaming) & \textbf{+0.805} $[+0.566, +1.059]$ & +0.113 $[-0.078, +0.316]$ & \textbf{+0.145} $[+0.008, +0.289]$ \\
vs.\ YingMusic-SVC & \textbf{+0.914} $[+0.684, +1.149]$ & \textbf{+0.289} $[+0.109, +0.481]$ & \textbf{+0.246} $[+0.082, +0.406]$ \\
vs.\ NeuCoSVC & \textbf{+1.520} $[+1.133, +1.875]$ & \textbf{+1.047} $[+0.777, +1.316]$ & \textbf{+1.152} $[+0.832, +1.484]$ \\
vs.\ FreeSVC & \textbf{+1.832} $[+1.410, +2.188]$ & \textbf{+1.191} $[+0.855, +1.500]$ & \textbf{+1.023} $[+0.727, +1.305]$ \\
\bottomrule
\end{tabular}
\caption{Pairwise subjective differences (TideSVC offline minus baseline, computed from unrounded ratings) with participant-clustered 95\% bootstrap CIs (256 paired ratings/comparison). \textbf{Bold} indicates CIs strictly excluding zero.}
\label{tab:subj_ci}
\end{table*}

Table~\ref{tab:app_stream} further compares chunk sizes and periodicity gating inside the 176-frame window. Two practical lessons emerge: first, short-chunk streaming requires right-context vocoder re-rendering with unity-sum linear cross-fading, because zero-right-context vocoding causes edge ringing and full-block constant-power overlap-add induces phase cancellation (leaving only 0--25/128 clips artifact-free); second, shrinking below 12 frames crosses a buffering knee near 186\,ms where sustained-vowel F0 RMSE degrades sharply even though 5--7\,Hz vibrato depth remains at 94--95\%. On a 10-song test (60--90\,s/track), 12f passes 10/10 artifact-free checks at 0.66\,GiB VRAM.

\section{Subjective Listening Protocol and Bootstrap CIs}
\label{app:subj}

For each of the 16 balanced bilingual listening items (8 Mandarin, 8 English; 144 anonymized samples total, 20--30\,min session), participants listen to the source singing reference (for CMOS), the target singer reference (for SMOS), and all nine anonymized system outputs in randomized order, rating each on 1--5 integer sliders for NMOS, SMOS, and CMOS. Below is the verbatim English translation of the pre-listening instructions presented to every participant before starting the test:

\noindent\fbox{\parbox{0.96\linewidth}{\footnotesize\ttfamily\linespread{0.84}\selectfont\raggedright
\textbf{TideSVC Subjective Listening Evaluation}\\
Thank you for participating in this evaluation comparing subjective singing quality across anonymized SVC systems. The test contains 16 tasks (8 Mandarin, 8 English; 144 anonymized samples total) and takes approximately 20--30 minutes.\\[2pt]
\textbf{Instructions:}\\
1. Please use high-quality headphones in a quiet environment (Google Chrome recommended; keep the page open if you need a break).\\
2. Each task provides a Source Singing Reference (for CMOS), a Target Singer Reference (for SMOS), and 9 anonymized samples in randomized order; sample numbers do not identify systems.\\
3. Rate every sample on three 1--5 integer scales (1 = lowest, 5 = highest):\\
\hspace*{6pt}- NMOS: Naturalness and audio quality.\\
\hspace*{6pt}- SMOS: Target timbre similarity to the Target Singer Reference.\\
\hspace*{6pt}- CMOS: Lyric content and singing correctness relative to the Source Singing Reference.
}}

\smallskip\noindent Table~\ref{tab:subj_ci} reports participant-clustered 95\% bootstrap CIs (10,000 resamples, seed 42); item-clustered checks (seed 1242) yield consistent rankings across all 36 pairs, keeping TideSVC first in NMOS and tied with HQ-SVC in CMOS.

\end{document}